%% file: main.tex
\documentclass[letter]{aa}
\usepackage{graphicx}
\usepackage[varg]{txfonts}
\usepackage{booktabs}
\usepackage{microtype}
\RequirePackage{etex}

\definecolor{linkblue}{HTML}{144E88}
\usepackage[colorlinks=true,linkcolor=linkblue,citecolor=linkblue,urlcolor=linkblue,
  bookmarksnumbered=true,hypertexnames=false,
  pdftitle={Orbital orientation and black hole mass of Cygnus X-1 with Gaia DR4 and VLBA},
  pdfauthor={Zheng-Long Wang, Bo Zhang, Yi-Zhong Fan},
  pdfsubject={Orbital orientation and black hole mass of Cygnus X-1},
  pdfkeywords={Cygnus X-1, Gaia DR4, VLBA, astrometry, black holes, X-ray binaries, interstellar extinction}]{hyperref}

\newcommand{\gaia}{\textit{Gaia}}
\newcommand{\uas}{\ensuremath{\mu\mathrm{as}}}
\newcommand{\msun}{\ensuremath{M_\odot}}
\newcommand{\mbh}{\ensuremath{M_{\rm BH}}}
\newcommand{\mstar}{\ensuremath{M_\star}}
\newcommand{\dpa}{\ensuremath{\Delta{\rm PA}}}
\newcommand{\ppole}{\ensuremath{{\rm PA}_{\rm pole}}}
\newcommand{\pjet}{\ensuremath{{\rm PA}_{\rm jet}}}

\begin{document}
\title{Orbital orientation and black hole mass of Cygnus X-1\\with \gaia{} DR4 and VLBA}
\titlerunning{Orbital orientation and black hole mass of Cygnus X-1}
\author{Zheng-Long Wang\inst{1,2} \and Bo Zhang\inst{1,2} \and Yi-Zhong Fan\inst{1,2}}
\authorrunning{Wang et al.}

\institute{
% Key Laboratory of Dark Matter and Space Astronomy,
Purple Mountain Observatory, Chinese Academy of Sciences,
Nanjing 210033, PR China\\
\email{yzfan@pmo.ac.cn}
\and
School of Astronomy and Space Science,
University of Science and Technology of China,
Hefei, Anhui 230026, PR China
}
\date{Received [date] / Accepted [date]}

\abstract{The orbital orientation and black hole mass of Cygnus X-1 are key probes of its formation, yet their determination has long relied on assumptions about jet--orbit alignment and the donor star's properties. We combine \gaia\ DR4 astrometry of the donor's photocentre with radial velocities remeasured from \gaia\ epoch spectra to break the phase--orientation degeneracy and determine the orbital orientation independently of radio data. Pairing this optical orbit with Very Long Baseline Array (VLBA) astrometry of the radio core tracks both components around their barycentre for the first time in a black hole X-ray binary. A joint fit to astrometry, radial velocities, light curves and the spectral energy distribution yields $\Omega = 89.7^{+9.1}_{-9.0}$~deg, consistent with the \gaia-only solution and placing the projected orbital pole $24.4^\circ$ east of the apparent radio jet ($2.7\sigma$). If the jet traces the black hole spin, this offset provides tentative evidence for spin--orbit misalignment. Astrometry and radial velocities alone yield a dynamical black hole mass of $14.7^{+8.3}_{-5.9}\,M_\odot$ without stellar models. Adding photometric constraints gives $19.5\pm1.0\,M_\odot$ assuming the extinction law of Gordon et al.~(2023) and negligible disc light. Although the improved \gaia\ parallax halves the statistical uncertainty by tightly constraining the donor radius, changing the extinction law over the same wavelength range shifts the mass by $3.2\,M_\odot$, about three times the statistical error. Our results provide a direct geometric test of natal kick models and show that interstellar extinction is a leading systematic limitation on measuring the black hole mass from the donor radius.}

\maketitle
\nolinenumbers
\raggedbottom

\section{Introduction}\label{sec:intro}

Over half a century ago, the orbital motion of the supergiant HDE~226868 provided dynamical evidence for a black hole in the high-mass X-ray binary \object{Cygnus X-1} \citep{Webster72,Bolton72}. Its mass and orbital orientation have long remained contested, even though both quantities carry direct information about its formation history.
The black hole mass constrains pre-collapse wind mass loss \citep{MJ21}, while any measurable spin–orbit misalignment can carry imprints of a natal kick.

Indirect spin–orbit and jet–orbit tilt estimates for Cygnus X-1 have long remained in mutual disagreement.
Its low velocity relative to Cyg~OB3 \citep{Rao20} limits the tilt to $\lesssim10^\circ$ \citep{MJ21}, and jet-bending models set a $3\sigma$ launch limit of $8.2^\circ$ \citep{Prabu26}; by contrast, wind-absorption models imply $20^\circ$--$30^\circ$ \citep{Z23}. Although the jet matches the X-ray polarisation angle and may trace the black hole spin \citep{IX22,St24}, earlier radio astrometry assumed jet--orbit alignment to constrain the orbit \citep{Reid11,MJ21}. Testing this requires an independent geometric measurement of the inclination $i$ and longitude of the ascending node $\Omega$.

The mass remains similarly debated, tied to the inclination, extinction and donor properties. Combining radial velocities (RVs), ellipsoidal light curves and a parallax-based radius, \citet{MJ21} found $\mbh=21.2\pm2.2\,\msun$, whereas spectroscopic modelling yields a likely upper limit of $17.5\,\msun$ at $i=27.5^\circ$ \citep{Ram25}. Resolving the discrepancy demands tighter dynamical mass measurements and a thorough re-examination of donor-radius systematics.

\gaia\ Data Release~4 (DR4) traces the donor-dominated optical photocentre, constraining $i$ and $\Omega$ geometrically \citep{Arenou26,Mazeh26}. In this nearly circular, low-inclination orbit, however, a phase shift mimics a sky rotation. Remeasuring Paschen RVs from 39 \gaia\ spectra \citep{RVS26} breaks this degeneracy, identifies the receding node, and yields $\Omega$ independently of radio data.

Combining this optical orbit with Very Long Baseline Array (VLBA) astrometry of the radio core \citep{Reid11,MJ21} extends joint \gaia--VLBI tracking from pulsar binaries \citep{Li26,Moldon26} to a black hole X-ray binary, allowing us to measure both masses dynamically from the two orbits and RVs without stellar models. Finally, as the improved \gaia\ parallax sharpens statistical precision, we add light curves and the spectral energy distribution (SED) to identify interstellar extinction as a leading systematic limitation on the radius-based mass.

\section{Observations and orbital modelling}\label{sec:model}

\subsection{Optical and radio astrometry}\label{sec:astro}

Our astrometric data set consists of 77 along-scan (AL) photocentre positions from \gaia\ DR4 (source 2059383668236814720, \citealt{Gaia16,DR4}) and 11 VLBA radio-core positions, five from 2009$-$2010 and six from 2016 \citep{Reid11,MJ21}. To suppress core shifts along the jet \citep{Jet01,B02,SZ07}, we project the east and north offsets $(E,N)$ perpendicular to the apparent jet axis,
\begin{equation}
 x_\perp=E\cos\pjet-N\sin\pjet .
 \label{eq:proj}
\end{equation}
For both campaigns we adopt $\pjet=-24.64^\circ$ east of north from the 2016 images (\citealt{Prabu26}; Appendix~\ref{app:data}). Wind bending or asymmetric absorption can still shift the core transversely.

\begin{figure}[!t]
 \centering
 \includegraphics[width=.975\columnwidth]{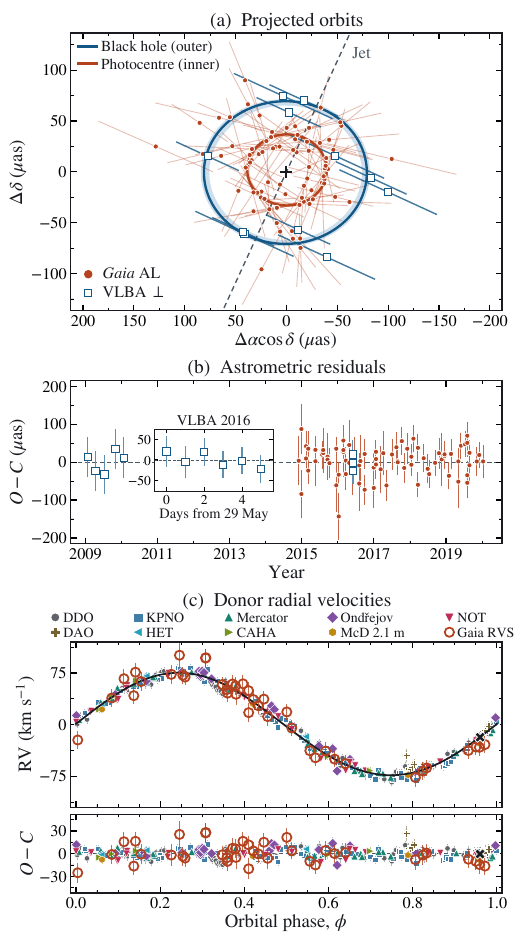}
 \caption{TLUSTY + G23 reference fit. \textit{(a)} Clockwise orbits of the black hole (outer) and photocentre (inner) about the barycentre (cross; north up, east left). Bands give pointwise 68\% normal intervals, the dashed line marks the apparent jet, and bars show $\pm1\sigma$ along the \gaia\ scan or across the jet. After subtracting position, proper motion, parallax and scan harmonics, each datum $y$ along $\boldsymbol u$ is placed at $\boldsymbol r+(y-\boldsymbol u\cdot\boldsymbol r)\boldsymbol u$; because the model $\boldsymbol r$ supplies the orthogonal coordinate, these are not independent 2D positions. \textit{(b)} 1D residuals, with 2016 VLBA epochs enlarged. \textit{(c)} Zero-point-subtracted RVs and residuals for 297 ground measurements (filled symbols; crosses for DAO/KPNO) and 39 \gaia\ spectra (orange rings), showing conditional total errors and the surface-corrected curve.}
 \label{fig:orbits}
\end{figure}

We fit a common parallax and binary orbit with separate positions and proper motions for relative frame drift (Appendix~\ref{app:data}). Measuring $\Omega$ east of north at the donor's receding node under a uniform $360^\circ$ prior, we report $i=\min(I,180^\circ-I)$ for directed inclination $I$. For the solution in Fig.~\ref{fig:orbits}a,b, the rms residuals are $38.9\,\uas$ along \gaia\ scans and $20.7\,\uas$ across the jet.

\subsection{Independent and joint Keplerian fits}\label{sec:astromass}
Because all 39 RVs carry a hot-star systematics flag in the \gaia\ pipeline \citep{RVS26}, we jointly fit Pa\,13 and Pa\,14 at each epoch without an external ephemeris (Appendix~\ref{app:rvs}). To compare the optical and radio orbits, we first model two disjoint data sets assuming circular motion, namely the \gaia\ scans with the Paschen RVs and the transverse VLBA positions with 297 ground RVs. The joint Keplerian fit then combines both astrometric series and all 336 RVs with free eccentricity $e$, using separate zero points and scatter for the six RV series (Fig.~\ref{fig:orbits}c; Appendix~\ref{app:data}).

We assume that the photocentre and RVs trace the donor's centre of mass, while $x_\perp$ traces the black hole's motion perpendicular to the jet. The donor and black hole angular semimajor axes ($a_G$ and $a_{\rm R}$) satisfy $a_{\rm R}/a_G=\mstar/\mbh$. For orbital period $P$ and parallax $\varpi$, Kepler's third law gives
\begin{equation}
 \frac{\mbh}{\msun}\simeq\frac{a_G(a_G+a_{\rm R})^2}{\varpi^3}\left(\frac{P}{\rm yr}\right)^{-2},
 \label{eq:axes}
\end{equation}
with $a_G$, $a_{\rm R}$ and $\varpi$ in the same angular units. Since the donor RV semiamplitude satisfies $a_G\sin i/\varpi=KP\sqrt{1-e^2}/(2\pi\,{\rm au})$, both masses follow dynamically without photometry or stellar models.

Keplerian fits assume isotropic orientations; the joint fit places uniform priors on $e\in[0,1)$, periastron argument $\omega$ and mean longitude. We average the astrometric likelihood for $I$, $\Omega$, $\varpi$ and $a_{\rm R}$ over joint RV posterior draws of $P$, $K$ and these parameters, requiring $0<a_G,a_{\rm R}<500\,\uas$ (Appendix~\ref{app:radio}).

\begin{figure}[!t]
 \centering
 \includegraphics[width=\columnwidth]{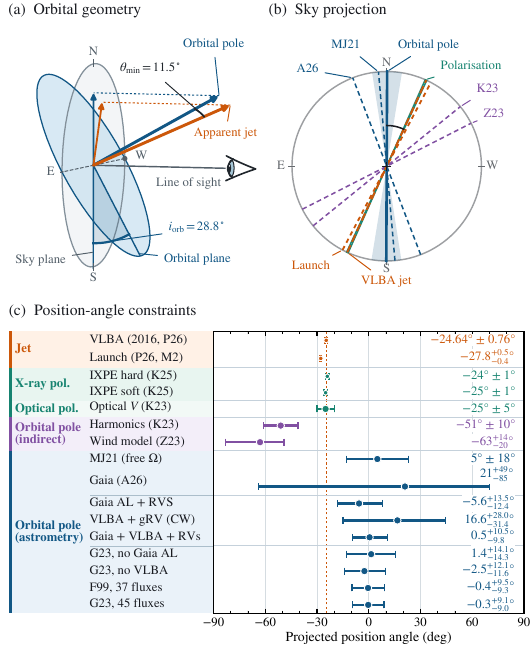}
 \caption{Orbital geometry and projected axes. \textit{(a)} Minimum spatial angle between the apparent jet and orbital pole at the reference $i$ and projected offset. \textit{(b)} Sky projection (north up, east left), with blue shading showing the reference pole's 68\% interval. \textit{(c)} Position angles east of north modulo $180^\circ$: orange marks the jet (dashed line for the apparent axis), green polarisation electric vectors, purple indirect poles and blue astrometric poles ($\Omega-90^\circ$). Bars show published $1\sigma$ or our 68\% intervals, except for the apparent jet (epoch standard deviation), Z23 (90\% at $b=0.5$, $-17^\circ$ jet) and A26 (unspecified). MJ21 retains optical constraints with a uniform node prior; CW is the clockwise solution with ground RVs (gRV). P26 (M2 for model~2), K25, K23, Z23, MJ21 and A26 refer to \citet{Prabu26}, \citet{Kravtsov25}, \citet{Opt23}, \citet{Z23}, \citet{MJ21} and \citet{Arenou26}; G23 and F99 denote zero-disc TLUSTY fits \citep{G23,F99}.}
 \label{fig:combined}
\end{figure}

\subsection{Roche model of the donor}\label{sec:fit}

Tidal distortion produces ellipsoidal variations that constrain $i$ at a given mass ratio and fractional radius, while uneven surface brightness shifts the photocentre and biases RVs \citep{Lucy05}. Incorporating the $UBV$ and \gaia\ $G$ light curves alongside the SED, astrometry and 336 RVs, we model the donor in ELC \citep{ELC} as a Roche equipotential set by gravity and rotation. Integrating over its visible surface yields the light curves, photocentre offsets and a phase-dependent RV correction common to all series (Appendix~\ref{app:joint}). Only the Roche fits assume clockwise motion ($I=180^\circ-i$, \citealt{Reid11}).

We fit TLUSTY spectra \citep{Hubeny25} and wind emission to the SED (Fig.~\ref{fig:checks}) to obtain the angular radius $\theta_\star$, identifying $d\theta_\star$ with the donor's volume-equivalent radius at distance $d$. Our reference fit adopts the extinction law of \citet[hereafter G23]{G23} across all 45 fluxes from the ultraviolet to $28.7\,\mu\mathrm{m}$. To compare with earlier Cygnus~X-1 SED studies \citep{CN09,Ram25}, we also test \citet[hereafter F99]{F99} against G23 over the same 37 fluxes through $K_{\mathrm{s}}$. Motivated by weak line dilution \citep{CN09}, we follow \citet{Orosz11} in neglecting optical disc light, extend this across the SED and test disc light separately.

To assess each astrometric series, we omit it while retaining all other data and priors; unless stated otherwise, we report posterior medians and central 68\% credible intervals.
\begin{table}[t]
 \caption{Orbital solutions and component masses.}
 \label{tab:fits}
 \centering
 \small\renewcommand{\arraystretch}{1.12}\setlength{\tabcolsep}{2pt}
 \begin{tabular*}{\columnwidth}{@{\extracolsep{\fill}}lcc@{}}
 \toprule
 Quantity & Astrometry + all RVs & TLUSTY + G23 \\ \midrule
 $P$ (d) & $5.599869\pm0.000010$ & $5.599871\pm0.000010$ \\
 $\Omega$ (deg) & $90.5^{+10.5}_{-9.8}$ & $89.7^{+9.1}_{-9.0}$ \\
 $i$ (deg) & $31.0^{+8.4}_{-5.6}$ & $28.8\pm1.1$ \\
 $e$ & $0.0137^{+0.0063}_{-0.0065}$ & $0.0162^{+0.0031}_{-0.0029}$ \\
 $\varpi$ ($\uas$) & $502\pm9$ & $502\pm8$ \\
 $K$ (km\,s$^{-1}$) & $74.29\pm0.46$ & $74.77^{+0.46}_{-0.47}$ \\
 $f(M)$ ($\msun$) & $0.238\pm0.004$ & $0.242\pm0.005$ \\
 $a_\star$ ($\uas$) & $37.3^{+7.4}_{-7.1}$ & $40.0\pm1.6$ \\
 $a_{\rm BH}$ ($\uas$) & $71.6^{+20.3}_{-20.1}$ & $80.3^{+3.6}_{-3.9}$ \\
 $\theta_\star$ ($\uas$) & --- & $49.5^{+1.4}_{-1.3}$ \\
 $\mstar$ ($\msun$) & $28.7^{+23.3}_{-15.1}$ & $39.1\pm4.0$ \\
 $\mbh$ ($\msun$) & $14.7^{+8.3}_{-5.9}$ & $19.5\pm1.0$ \\
 \bottomrule
 \end{tabular*}
 \tablefoot{Both fits use 77 \gaia\ scans, 11 transverse VLBA positions, 297 ground and 39 \gaia\ RVs. The Keplerian fit sets $a_\star=a_G$ and $a_{\rm BH}=a_{\rm R}$; the Roche fit adds light curves, donor constraints and 45 fluxes.}
\end{table}

\section{Results}\label{sec:results}

\subsection{Orbital orientation from optical and radio data}\label{sec:mass}

\gaia\ astrometry and spectroscopy alone determine $\Omega=84.4^{+13.5}_{-12.4}$\,deg independently of radio data (Fig.~\ref{fig:combined}c), with the 39 Paschen RVs yielding $P=5.59972\pm0.00029$~d and fixing the phase without an external ephemeris. Independently, the VLBA positions and ground RVs give $\Omega=106.6^{+28.0}_{-31.4}$\,deg for clockwise motion; only this branch overlaps the \gaia-only 68\% interval, whereas both mirror solutions overlap at 95\% (Appendix~\ref{app:radio}).

Combining both sets in the joint Keplerian fit tightens the node to $\Omega=90.5^{+10.5}_{-9.8}$\,deg (Table~\ref{tab:fits}); omitting the \gaia\ RVs shifts the median by only $0.4^\circ$, since the ground RVs already anchor the phase. The reference Roche fit (Fig.~\ref{fig:orbits}a) gives $\Omega=89.7^{+9.1}_{-9.0}$\,deg---within $1^\circ$ of this value---with a 68\% interval 36\% narrower than without \gaia\ and 23\% narrower than without VLBA (Fig.~\ref{fig:combined}c). 

\subsection{Dynamical and Roche-model masses}

Astrometry and RVs alone yield a dynamical mass of $\mbh=14.7^{+8.3}_{-5.9}\,\msun$ (95\% credible interval $4.8$--$33.7\,\msun$) without stellar models; its 68\% interval spans the mass estimate of \citet{MJ21} and the likely upper limit of \citet{Ram25}. The error budget is dominated by the radio-core angular semimajor axis, $a_{\rm R}=71.6^{+20.3}_{-20.1}\,\uas$, which enters through $(a_G+a_{\rm R})^2$ in Eq.~(\ref{eq:axes}).

In the Roche model, the donor radius and ellipsoidal light curves tightly constrain the orbital separation. With G23 and no disc light, we obtain $\mbh=19.5\pm1.0\,\msun$ and $i=28.8\pm1.1$\,deg (Table~\ref{tab:fits}); omitting the VLBA positions leaves both virtually unchanged ($19.5\pm1.0\,\msun$ and $28.9^\circ$). Radio astrometry thus sharpens $\Omega$ with little effect on the Roche-model mass.

\subsection{The role of parallax and disc light}\label{sec:ext}

Adding the \gaia\ scans collapses the difference in median $\mbh$ between the zero-disc and free-disc G23 fits from $8.5$ to $1.4\,\msun$ (Appendix~\ref{app:disc}), driving the two solutions in opposite directions. Without disc light, \gaia\ raises $\varpi$ from $463^{+34}_{-30}$ to $502\pm8\,\uas$; at nearly constant $\theta_\star\simeq49.5\,\uas$, the shorter distance shrinks the donor radius $R_\star$ from $23.1$ to $21.2\,R_\odot$ and lowers $\mbh$ from $21.7\pm2.2$ to $19.5\pm1.0\,\msun$. While $i$ barely shifts ($29.1^\circ$ to $28.8^\circ$), the 68\% intervals for $\varpi$, $R_\star$ and $\mbh$ narrow by 74\%, 60\% and 53\%.

With free disc flux, adding the \gaia\ scans instead raises $\mbh$ from $13.2^{+4.1}_{-2.5}$ to $18.1^{+1.4}_{-1.8}\,\msun$. Because the black hole orbits in antiphase with the donor, even faint disc emission dilutes the ellipsoidal modulation and pulls the photocentre towards the black hole: at mean stellar brightness, a disc supplying just 3.86\% of the $G$ flux cuts the donor's orbital contribution to the photocentre displacement by 11.4\% (Eq.~\ref{eq:pc}). Through both distance and photocentre motion, the \gaia\ scans suppress the $V$-band disc-to-star flux ratio $d_V$ from $0.372^{+0.157}_{-0.226}$ to $0.035^{+0.058}_{-0.028}$. Attributing more flux to the donor raises $\theta_\star$ from $40.4$ to $47.8\,\uas$, increasing $R_\star$ from $18.9$ to $20.5\,R_\odot$ despite the shorter distance. Reduced dilution also permits a smaller intrinsic ellipsoidal amplitude, lowering $i$ from $33.7^\circ$ to $29.4^\circ$ and raising $\mstar$ from $27.1$ to $35.5\,\msun$; at nearly fixed mass function, both changes drive $\mbh$ upwards.

\section{Discussion}\label{sec:discussion}

\subsection{Possible jet--orbit misalignment}\label{sec:robust}

Our astrometry provides a direct geometric test of jet--orbit alignment, yielding tentative evidence for a projected offset (Fig.~\ref{fig:combined}b,c). Defining $\dpa=\ppole-\pjet$ modulo $180^\circ$ in $[-90^\circ,90^\circ)$ with $\ppole=\Omega-90^\circ$, the reference pole lies $24.4^\circ$ east of the 2016 jet (95\% interval $6.8^\circ$--$42.6^\circ$), with $P(\dpa<0)=0.33\%$ (a one-sided $2.7\sigma$ Gaussian tail). Determined independently of the jet, the \gaia-only orbit favours the same eastward direction ($\dpa=19.1^\circ$, 95\% interval $-5.0^\circ$ to $47.6^\circ$), while our joint $\Omega$ agrees with the uniform-prior solution of \citet{MJ21} at half the uncertainty. Using the $-17^\circ$ inner jet (\citealt{Jet01}; Appendix~\ref{app:data}) instead shifts $\Omega$ by only $1.9^\circ$ to $87.9^\circ$, yet lowers $\dpa$ to $14.9^\circ$ (95\% interval $-2.2^\circ$ to $32.4^\circ$); the offset significance thus depends on the jet axis.

If this misalignment is real, it has direct implications for the inner accretion flow and stellar wind. Whereas the orbital pole runs nearly north--south, the radio jet and the intrinsic optical and X-ray polarisation angles cluster near $-25^\circ$ (\citealt{Opt23,Kravtsov25}; Fig.~\ref{fig:combined}b,c); even as the X-ray polarisation degree nearly halves from the hard to the soft state, its position angle remains aligned with the jet rather than the orbital axis. A genuine offset would thus imply that the inner accretion flow tracks the jet---and presumably the black hole spin---rather than the outer binary orbit. Moreover, the eastward sign opposes the $46^\circ$ westward pole predicted by the wind-absorption model of \citet{Z23} ($b=0.5$, $-17^\circ$ jet), directly challenging that geometry.

A real offset of this scale would also strain current limits on jet bending and the natal kick. Even with low-inclination projection, our median geometry corresponds to a minimum spatial tilt of $11.5^\circ$ for the apparent jet (Fig.~\ref{fig:combined}a) and $12.9^\circ$ for the launch axis of \citet{Prabu26}. A true tilt near these values would exceed both their $8.2^\circ$ ($3\sigma$) launch-axis limit (best fit $5.2^{+1.0}_{-1.1}$\,deg) and the $\sim10^\circ$ ceiling inferred from Cyg~OB3 kinematics \citep{MJ21}, pointing either to stronger wind-induced jet bending than currently modelled or to a larger spin--orbit tilt at collapse than the space velocity alone suggests. Because our 95\% interval for the launch axis ($9.9^\circ$--$45.8^\circ$) still overlaps the $\le17.2^\circ$ offset allowed by an $8.2^\circ$ tilt at $i=28.8^\circ$ (Appendix~\ref{app:jet}), smaller tilts remain permitted within our uncertainties.

\subsection{Extinction and the black hole mass scale}

With \gaia\ DR4 halving the statistical error and suppressing disc-light sensitivity, the radius-based mass scale now hinges on how extinction sets $\theta_\star$: at fixed distance and period, ellipsoidal modulation fixes the fractional donor radius, so total mass scales as $\theta_\star^3$. Over the same 37 fluxes through $K_{\rm s}$, replacing G23 with F99 in the zero-disc TLUSTY fit lowers $R_V$ and shrinks $R_\star$ from $21.2$ to $18.6\,R_\odot$ (Table~\ref{tab:ext}). While $i$ and $\Omega$ change by $<0.5^\circ$ (Fig.~\ref{fig:combined}c), $\mbh$ drops from $19.46^{+1.06}_{-1.07}$ to $16.22^{+1.08}_{-1.09}\,\msun$, a $3.24\,\msun$ offset about three times the statistical error. This shift alone moves $\mbh$ below the $17.5\,\msun$ limit of \citet{Ram25} and is comparable to the mass discrepancy in the literature.

The extinction law dominates our systematic budget. Replacing G23 with F99 still lowers $\mbh$ by $2.83\,\msun$ with free disc light and by $4.26\,\msun$ with zero-disc LTE ATLAS9 atmospheres (\citealp{CK03}; Table~\ref{tab:atmos}), whereas freeing disc light, switching atmospheres, or adding mid-infrared fluxes each shifts $\mbh$ by at most $1.6\,\msun$ (Appendices~\ref{app:data} and~\ref{app:joint}). Although G23 fits the \gaia\ BP/RP fluxes with smaller excess scatter than F99 (Appendix~\ref{app:xp}), extinction remains a leading limitation on constraining wind mass loss from radius-based masses \citep{MJ21}.

An independent angular diameter for the donor would distinguish the two radii, while tighter orbital astrometry and simultaneous radio imaging will sharpen the dynamical mass and separate wind bending from an intrinsic launch tilt.

\section*{Data availability}

Appendices~\ref{app:data} and~\ref{app:rvs} identify the data sources. Table~\ref{tab:rvs} lists the RVs derived from the \gaia\ spectra.

\begin{acknowledgements}

This work is supported by the National Natural Science Foundation of China (Grant No. 12588101). We used data from the European Space Agency mission \gaia, processed by the \gaia\ Data Processing and Analysis Consortium. We acknowledge observations obtained with the Nordic Optical Telescope and the Mercator Telescope on La Palma, and data from the Mikulski Archive for Space Telescopes and the ESA archives. 

\end{acknowledgements}

\bibliographystyle{aa}
\bibliography{references}
\clearpage
\begin{appendix}
\nolinenumbers
\input{appendices}
\end{appendix}
\end{document}

%% file: appendices.tex
\makeatletter
\newcommand{\figcaptype}{\def\@captype{figure}}
\makeatother
\twocolumn[{
\begin{minipage}{\textwidth}
\section{Observations and data processing}\label{app:data}
\figcaptype
\centering
\includegraphics[width=.65\textwidth,trim=0 5 0 8,clip]{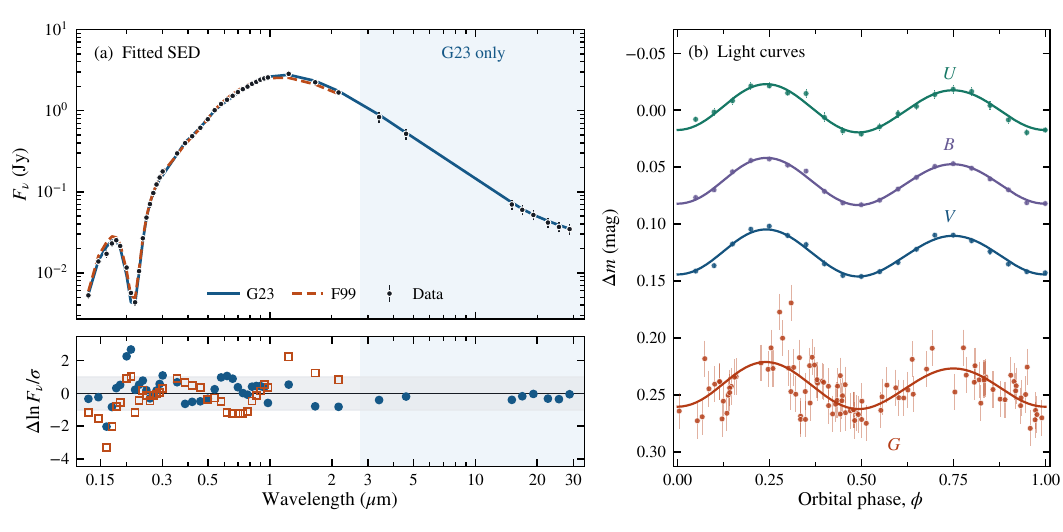}
\caption{\textit{(a)} Observed SED (black, G23 errors) and median fluxes for G23 (blue, 45 points) and F99 (orange, 37 through $K_{\rm s}$). Only G23 includes WISE and Spitzer (shaded). Circles (G23) and squares (F99) show $\ln(F_{\rm obs}/F_{\rm med})$ divided by the marginal log-flux error including fitted scatter. \textit{(b)} G23 light curves offset by 0, 0.064, 0.128 and 0.245~mag in $U,B,V,G$. Bars show $UBV$ bin errors and fitted $G$ scatter.}
\label{fig:checks}
\par\smallskip
\end{minipage}
}]
\setlength{\intextsep}{6pt plus 1pt minus 1pt}
\small
\subsection{Astrometric measurements and uncertainties}

Default \texttt{nsstools} processing \citep{Arenou26} retained 77 of 101 \gaia\ Archive transits (median error $38\,\uas$), rejecting six without usable CCD data, two on timing cuts, four flagged completely, eight with fewer than five post-clipping samples and four on the close-pair filter, with no orbital residual cut.

We fit third and fifth scan-angle harmonics \citep{Holl23} and add the fixed DR4 \texttt{tentative\_parallax\_bias} ($-49.6\,\uas$) to the model parallax in the \gaia\ likelihood. For transit errors $s_j$ and scan angles $\psi_j$, we adopt
\begin{equation}
 C_{jk}=s_js_k[(1-\rho)\delta_{jk}+\rho K_{jk}],
 \label{eq:cov}
\end{equation}
where $\delta_{jk}$ is the Kronecker delta; 49 control stars give $\rho=0.01$ and $K_{jk}=\exp\{[\cos(\psi_j-\psi_k)-1]/(\pi/3)^2\}$. The eight optical linear terms comprise two positions, two proper motions and four harmonic coefficients. The radio fit uses a transverse position and proper motion. The residual quadratic forms are 58.8 (77 scans) and 2.35 (11 VLBA epochs).

We project the \href{https://github.com/bersavosh/CygX-1_JMJ2021}{VLBA positions} \citep{MJ21} assuming independent east and north errors. We fold 44 \href{https://github.com/BHXRBs/Cygnus-X-1-Jet-bending}{jet angles} \citep{Prabu26} into $[-90^\circ,90^\circ)$ and average them separately for each side at each epoch. The mean of these 12 averages gives the projection axis. For the $-17^\circ$ inner jet test (Sect.~\ref{sec:robust}), we reweight the reference posterior by the ratio of transverse VLBA likelihoods.

Figures~\ref{fig:orbits} and~\ref{fig:checks}b show one G23 draw with its conditional median $\Omega$. Phase starts at donor true longitude $270^\circ$ at BMJD~57934.61779 (TCB), with $P=5.5998694$~d.

\subsection{From projected to spatial angles}\label{app:jet}
The angle between the orbital pole and the plane containing the jet and line of sight gives the geometric minimum $\theta_{\min}=\arcsin(\sin i\,|\sin\dpa|)$. At the posterior medians this is $11.5^\circ$ for the apparent jet and $12.9^\circ$ for the model~2 launch axis ($-27.8^\circ$, \citealt{Prabu26}). At $i=28.8^\circ$, a tilt $\leq8.2^\circ$ permits $|\dpa|\leq17.2^\circ$.

\subsection{Radial velocities}

The 297 ground RVs comprise 108 from \citet{Gies03}, 121 from \citet{Gies08} (including DAO/KPNO), 22 from MONOS \citep{MONOS}, 15 archival NOT/FIES measurements \citep{FIES} and 31 Mercator/HERMES nightly means \citep{Raskin11,Hermes}. We convert MONOS times from assumed heliocentric UTC to barycentric TCB and exclude HERMES nights within 0.5~d of earlier observations.

Together with 39 \gaia\ RVs (Appendix~\ref{app:rvs}), we fit six series $s$ using
\begin{equation}
 v_s=\gamma_s+K[\cos(\nu+\omega)+e\cos\omega]+\Delta v_{\rm surf}(\phi),
 \label{eq:rv}
\end{equation}
where $\gamma_s$ is the zero point, $\nu$ the true anomaly and $\omega$ the donor's argument of periastron; $\Delta v_{\rm surf}(\phi)$ vanishes in Keplerian fits, and wind effects may vary with phase \citep{Gies86,Sowers98,Tar03}.

Independent Gaussian errors have variance $\sigma_j^2+\tau_s^2$ for \gaia\ and \citet{Gies08} (formal error $\sigma_j$), and $\tau_s^2$ otherwise, marginalised over flat priors on $\gamma_s\in\mathbb R$ and $\tau_s\geq0$. In the reference fit, median excess scatters are 10.0 and 5.3~km\,s$^{-1}$ for \gaia\ and \citet{Gies08}; median total scatters are 5.4, 5.1, 4.7 and 4.1~km\,s$^{-1}$ for \citet{Gies03}, MONOS, FIES and HERMES.

\subsection{Spectral energy distribution and calibration}\label{sec:fluxes}

Both extinction laws use 17 IUE windows (MAST and ESA), 17 DR4 BP/RP windows (ESA \gaia\ Archive) and 2MASS $JHK_{\rm s}$ \citep{MASS,Cohen03}.

For G23 we add WISE All-Sky J195821.67+351205.7 \citep{WISE}, converting the partially saturated profile-fit magnitudes $W1=6.425$ and $W2=6.302$ to 0.833 and 0.518~Jy at 3.4 and $4.6\,\mu{\rm m}$ using the \href{https://irsa.ipac.caltech.edu/data/WISE/docs/release/All-Sky/expsup/sec4_4h.html}{All-Sky zero points} without further saturation or colour corrections. We also include the merged 2~July~2005 Spitzer/IRS spectrum (\citealt{IRS}; AORKEY~13184768), attributed to the donor by \citet[observation~3]{Rahoui11}, taking median wavelengths and fluxes of unflagged LL2 and LL1 samples in six bins (14--16, 16--18, 18--20, 21--24, 24--27 and $27$--$30.5\,\mu{\rm m}$). Adding these eight mid-infrared points increases the TLUSTY $\mbh$ by $0.04\,\msun$ without disc light and by $0.20\,\msun$ with free disc light.

We propagate the GaiaXPy~3.0 covariance to BP/RP, adopt errors of 7.5--8.2\% (IUE), 12\% (WISE) and 6\% (IRS), and add 3\% in quadrature to 2MASS errors. Correlated calibration errors are 6.5\% per IUE camera, 2.5\% for BP/RP, 3.5\% for 2MASS, 10\% for WISE and 13\% for IRS. The 45-point fit (Table~\ref{tab:ext}) has a median SED quadratic form of 45.6.

\begin{table}[!ht]
\caption{Zero-disc TLUSTY donor parameters by law and flux count.}\label{tab:ext}
\centering
\footnotesize\renewcommand{\arraystretch}{1.02}\setlength{\tabcolsep}{1.2pt}
\begin{tabular*}{\columnwidth}{@{\extracolsep{\fill}}lccc@{}}
\toprule
Quantity & G23 (45) & G23 (37) & F99 (37) \\ \midrule
$T_{\rm eff}$ (kK) & $31.38^{+0.73}_{-0.75}$ & $31.32^{+0.75}_{-0.77}$ & $29.91^{+0.73}_{-0.71}$ \\
$\log g$ (cgs) & $3.378^{+0.025}_{-0.029}$ & $3.378^{+0.025}_{-0.028}$ & $3.360^{+0.022}_{-0.028}$ \\
$E(B-V)$ (mag) & $1.099\pm0.005$ & $1.098^{+0.005}_{-0.006}$ & $1.097\pm0.011$ \\
$R_V$ & $3.26\pm0.03$ & $3.26\pm0.04$ & $2.98^{+0.03}_{-0.04}$ \\
$\theta_\star$ ($\uas$) & $49.5^{+1.4}_{-1.3}$ & $49.5^{+1.5}_{-1.4}$ & $43.4\pm1.8$ \\
$R_\star$ ($R_\odot$) & $21.2\pm0.7$ & $21.2\pm0.7$ & $18.6\pm0.8$ \\
$\mstar$ ($\msun$) & $39.1\pm4.0$ & $39.1^{+4.3}_{-4.1}$ & $28.8^{+3.9}_{-3.7}$ \\
$i$ (deg) & $28.8\pm1.1$ & $28.9^{+1.2}_{-1.1}$ & $29.1\pm1.1$ \\
\bottomrule
\end{tabular*}
\end{table}

\clearpage
\section{Spectroscopy and orbital constraints}\label{app:rvs}
\subsection{Radial velocities from the \gaia\ epoch spectra}

The pipeline RVs for all 39 \gaia\ Radial Velocity Spectrometer (RVS) transits have \texttt{rv\_invalid\_reason}$=2$. Bit~1 flags possible systematic RV offsets in hot stars \citep[Sect.~5]{RVS26}. We therefore remeasured velocities directly from the barycentric spectra (ESA \gaia\ Archive) without an external ephemeris.

\begin{figure}[!ht]
\centering
\includegraphics[width=\columnwidth]{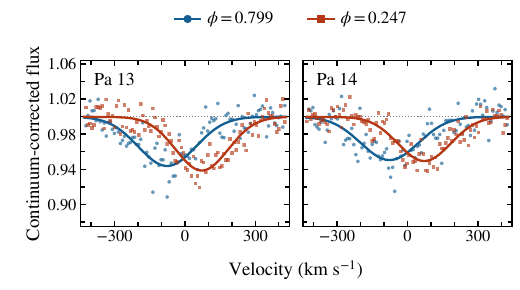}
\caption{Paschen profiles at the epochs closest to quadrature (Table~\ref{tab:rvs}). Points show the continuum-subtracted fluxes shifted up by unity. Curves show the simultaneous fits to both lines.}
\label{fig:pa}
\end{figure}

Per transit, we jointly fit Pa\,13 and Pa\,14 (vacuum wavelengths 866.7450 and 860.0805~nm, Fig.~\ref{fig:pa}) within $\pm430\,{\rm km\,s^{-1}}$, retaining finite fluxes with positive finite errors. Both lines share $v$ and width $w$,
\begin{equation}
 F_\ell(u)=a_\ell+b_\ell u-D_\ell
 \exp\!\left[-\frac{(u-v)^2}{2w^2}\right],
 \quad u=c(\lambda/\lambda_\ell-1),
\end{equation}
with separate linear continua and depths $D_\ell$. We use inverse-variance weights under $|v|\leq200$ and $50\leq w\leq170\,{\rm km\,s^{-1}}$; no fit hits a bound. Formal errors from local curvature neglect pixel-to-pixel correlations and have median $7.4\,{\rm km\,s^{-1}}$ (Table~\ref{tab:rvs}).

\subsection{Period, phase and orientation}
We first searched the 39 Paschen RVs for periods of 2--20~d using a Lomb--Scargle periodogram. Around the strongest peak, we fit $v=\gamma+K_{\rm Pa}\sin(2\pi\phi)$ with $\phi=(t-T_0)/P\bmod 1$ and uniform priors on $P$ (5.54--5.66~d), phase (one cycle) and $K_{\rm Pa}$ (30--140~km\,s$^{-1}$). Spectroscopy alone yields $P=5.59972\pm0.00029$~d and $K_{\rm Pa}=80.2^{+3.2}_{-3.1}\,{\rm km\,s^{-1}}$.

For a circular orbit, the along-scan displacement $y_{\rm orb}$ at scan angle $\psi$ relates to the spectroscopic phase via $\delta=\psi-\Omega$,
\begin{eqnarray}
 y_{\rm orb}&=&a_G[\sin(2\pi\phi)\cos\delta
 -\cos I\cos(2\pi\phi)\sin\delta],\\
 \frac{a_G}{\varpi}&=&\frac{K_{\rm Pa} P}{2\pi\,{\rm au}\,\sin I}.\label{eq:gaialink}
\end{eqnarray}
We adopt the covariance in Eq.~(\ref{eq:cov}), the scan-angle harmonics of Appendix~\ref{app:data}, a uniform parallax prior over 0.1--1~mas and the bound $0<a_G<500\,\uas$, treating RV and astrometric errors as independent even for the 31 shared transits.

Combining the \gaia\ spectra and scans gives $P=5.59977^{+0.00029}_{-0.00028}$~d, $a_G=38.1^{+7.4}_{-6.9}\,\uas$, an excess RV scatter of $9.2\,{\rm km\,s^{-1}}$ and a 95\% credible interval of $60.4^\circ$--$113.0^\circ$ for $\Omega$.

\newpage
\subsection{Radio and joint Keplerian orbits}\label{app:radio}
We average the VLBA likelihood over equal-weight draws from the joint period--phase posterior of the 297 ground-based RVs (five zero points, with uniform priors on $P\in[5.598,5.602]$~d and $K\in[30,140]\,{\rm km\,s^{-1}}$), adopting uniform priors on $\varpi\in[0.1,1]$~mas and $a_{\rm R}\in[0,0.5]$~mas. The joint eccentric fit uses the same bounds, averaging the combined astrometric likelihood over posterior draws from all 336 RVs.

For $\psi=\pjet+90^\circ$, the reflection $(\Omega,I)\mapsto(2\psi-\Omega,180^\circ-I)$ preserves $x_\perp$. Clockwise and counterclockwise branches give $\Omega=106.6^{+28.0}_{-31.4}$ and $24.1^{+31.4}_{-28.0}$\,deg; only the clockwise branch overlaps the \gaia-only 68\% interval, while both overlap at 95\%.

We also tested the sensitivity of the joint Keplerian fit to RV inputs and eccentricity. Omitting the \gaia\ RVs gives $\mbh=14.7\,\msun$, $i=30.9^\circ$ and $\Omega=90.9^\circ$; a circular fit with all RVs gives the same median mass. Using astrometry alone with a circular orbit, $P=5.599829$~d \citep{B99}, free phase and uniform priors on both semimajor axes yields a 68\% mass interval of $12.4$--$45.9\,\msun$.

\begin{table}[!t]
\caption{Paschen velocities measured from the 39 \gaia\ RVS spectra.}\label{tab:rvs}
\centering
\renewcommand{\arraystretch}{1.02}\footnotesize
\begin{tabular*}{\columnwidth}{@{\extracolsep{\fill}}rrrrc@{}}
\toprule
BMJD (TCB) & $\phi$ & $v$ & $\sigma_v$ & AL \\
(d) & & \multicolumn{2}{c}{$({\rm km\,s^{-1}})$} & \\ \midrule
56962.37040 & 0.372 & $+44.32$ & 10.95 & N \\
56992.85508 & 0.815 & $-67.11$ & 8.12 & Y \\
57019.35098 & 0.547 & $-37.56$ & 5.93 & Y \\
57019.42498 & 0.560 & $-47.84$ & 6.29 & Y \\
57240.25814 & 0.996 & $-22.00$ & 8.47 & Y \\
57283.94872 & 0.799 & $-76.40$ & 8.60 & Y \\
57372.47226 & 0.607 & $-49.76$ & 6.32 & Y \\
57444.63450 & 0.494 & $+18.69$ & 6.66 & Y \\
57504.19794 & 0.130 & $+42.35$ & 6.63 & Y \\
57540.34810 & 0.586 & $-38.12$ & 7.71 & Y \\
57560.84919 & 0.247 & $+71.88$ & 7.25 & Y \\
57617.37091 & 0.341 & $+58.46$ & 5.84 & Y \\
57659.99126 & 0.952 & $-32.64$ & 6.50 & Y \\
57660.06526 & 0.965 & $-28.63$ & 6.42 & Y \\
57715.28683 & 0.826 & $-62.61$ & 6.13 & N \\
57752.69357 & 0.506 & $-4.47$ & 5.72 & Y \\
57774.77210 & 0.449 & $+11.97$ & 9.16 & Y \\
57822.24100 & 0.926 & $-37.21$ & 6.87 & Y \\
57880.97887 & 0.415 & $+36.74$ & 6.32 & Y \\
57919.19595 & 0.240 & $+101.00$ & 14.92 & N \\
57919.26996 & 0.253 & $+69.29$ & 6.77 & N \\
57981.63873 & 0.391 & $+59.53$ & 7.33 & N \\
57981.71273 & 0.404 & $+49.62$ & 6.77 & Y \\
58091.89115 & 0.080 & $+38.94$ & 7.58 & Y \\
58153.80472 & 0.136 & $+76.38$ & 8.04 & N \\
58153.87876 & 0.150 & $+62.87$ & 8.78 & Y \\
58199.54005 & 0.304 & $+97.37$ & 8.19 & Y \\
58439.87492 & 0.222 & $+73.23$ & 9.74 & Y \\
58468.61463 & 0.355 & $+51.17$ & 7.12 & Y \\
58468.68866 & 0.368 & $+59.34$ & 8.25 & Y \\
58513.42113 & 0.356 & $+45.98$ & 8.18 & Y \\
58576.58884 & 0.637 & $-56.31$ & 7.62 & N \\
58608.32671 & 0.304 & $+96.83$ & 9.47 & Y \\
58634.32189 & 0.946 & $-32.22$ & 6.10 & Y \\
58698.62634 & 0.430 & $+27.71$ & 7.44 & Y \\
58698.70035 & 0.443 & $+37.32$ & 7.29 & Y \\
58720.72148 & 0.376 & $+56.31$ & 7.60 & Y \\
58720.89758 & 0.407 & $+17.73$ & 10.00 & Y \\
58859.23529 & 0.111 & $+66.97$ & 8.79 & N \\
\bottomrule
\end{tabular*}
\tablefoot{The barycentric RVs include the zero point. Formal $1\sigma$ errors exclude excess scatter. Y marks a retained AL transit. We compute phase with $P=5.59977310$~d and $T_0=57934.65021$~BMJD (TCB), when the fitted RV crosses $\gamma$ from below. Figure~\ref{fig:orbits}c uses the eccentric G23 ephemeris.}
\end{table}
\clearpage
\setlength{\textfloatsep}{9pt plus 1pt minus 2pt}
\setlength{\intextsep}{7pt plus 1pt minus 2pt}
\section{Stellar modelling and inference}\label{app:joint}
\subsection{Optical photocentre and stellar surface}
The surface-corrected donor RV semiamplitude $K$ gives
\[
 f(M)=\frac{P K^3(1-e^2)^{3/2}}{2\pi G_{\rm N}}=\frac{(\mbh\sin i)^3}{(\mbh+\mstar)^2},
\]
where $G_{\rm N}$ is the gravitational constant.

The components orbit in antiphase, $\boldsymbol r_{\rm BH}=-q\boldsymbol r_\star$ with $q=\mstar/\mbh$; the wind follows the donor and the disc follows the black hole. For their $G$ fluxes $w_G$ and $d_G$ relative to the instantaneous stellar flux, the photocentre is
\begin{equation}
 \boldsymbol r_G =
 \frac{(1+w_G)\boldsymbol r_\star+d_G\boldsymbol r_{\rm BH}
       +\boldsymbol\epsilon_\star}{1+w_G+d_G},
 \label{eq:pc}
\end{equation}
where $\boldsymbol\epsilon_\star$ is the stellar light-centre offset from the donor centre of mass. Even a small disc fraction $f_{{\rm d},G}=d_G/(1+w_G+d_G)$ reduces the orbit via the factor $1-(1+q)f_{{\rm d},G}$ on $\boldsymbol r_\star$. Over the 77 scans, the rms photocentre offset from the donor centre is $4.66\,\uas$ with free disc light ($1.26\,\uas$ from the surface term alone), $3.16\,\uas$ with a weak disc (2\% optical disc; Appendix~\ref{app:xp}) and $1.35\,\uas$ without a disc.

We fit a common phase shift to the 60 $UBV$ bins \citep{Orosz11,MJ21} and a zero point and excess scatter to 100 DR4 $G$ magnitudes (ESA \gaia\ Archive). ELC \citep{ELC,MJ21} uses a $70\times30$ mesh, gravity-darkening exponent 0.25 and aligned stellar spin with free rotation rate. We normalise local $UBVRIJ$ intensities to disc averages at $30\,000$~K and $\log g=3.25$, interpolate these ratios linearly in wavelength for $G$ and integrate against the observed mean BP/RP spectrum weighted by $\lambda S_G(\lambda)$ (passband response $S_G$). Surface integrals of intensity and its first spatial moments at 20 phases give the light curves and photocentre.

Cubic polynomials in the first eight parameters of Table~\ref{tab:priors} predict eight Fourier harmonics and $\log g$ from 3035 models ($UBV$, RVs) and 2298 models ($G$, photocentre), with tenfold weight on local residuals. Leave-one-out 95th-percentile rms errors are 1.24, 1.26, 1.27 and 1.53~mmag in $U,B,V,G$, $0.022\,{\rm km\,s^{-1}}$ in RV and $0.098\,\uas$ in position at $\varpi=0.495$~mas (local $G$ error 0.20~mmag).

\subsection{Angular radius and extinction}\label{app:xp}

We scale the emergent stellar flux by $\theta_\star^2$ and identify $d\theta_\star$ with the volume-equivalent Roche radius at distance $d$, interpolating the log surface flux of 39 non-LTE TLUSTY spectra \citep{Hubeny25} from BEAST \citep[$Z=0.017$, microturbulence $2\,{\rm km\,s^{-1}}$;][]{BEAST} on a triangular grid in $(T_{\rm eff}/(2500\,{\rm K}),4\log g)$ while retaining Roche intensities for surface integrals.

For wind free--free emission \citep{W75}, we adopt the outer-wind form of \citet{Rahoui11}, $F_\nu\propto\nu^\alpha\exp[-h\nu/(k_{\rm B}T_{\rm w})]$ with $T_{\rm w}=0.5T_{\rm eff}$. In free-disc fits \citep{SS73}, we add $F_\nu\propto\nu^{1/3}[1+(\lambda/\lambda_t)^2]^{-5/6}$. All components share the same extinction and are integrated over 24 bins in $G$, with wind and disc fluxes held constant with phase.

For the 17 BP/RP log fluxes, we adopt
\begin{equation}
 C=C_{\rm XP}+0.025^2\boldsymbol{1}\boldsymbol{1}^{\mathsf T}+s_{\rm XP}^2 I,
\end{equation}
combining propagated covariance, correlated calibration error and excess scatter ($I$ is the identity matrix). We retain $\ln\det C$ in the likelihood. The 45-flux G23 fit gives $s_{\rm XP}=1.88^{+0.51}_{-0.36}\%$. For the same 37 fluxes we find $1.90^{+0.51}_{-0.37}\%$ (G23) and $3.17^{+0.87}_{-0.61}\%$ (F99). We place uniform priors on $\lambda_t\in[0.4,3.5]\,\mu{\rm m}$ and $d_V\in[0,0.6]$ at $0.55\,\mu{\rm m}$; the weak-disc fit fixes $d_V=1/49$, corresponding to the 2\% optical disc fraction in star plus disc light excluding the wind \citep{CN09}.

\subsection{Priors and posterior sampling}
\begin{table}[!ht]
\caption{Uniform prior bounds for the reference Roche fit.}\label{tab:priors}
\centering\small\renewcommand{\arraystretch}{.94}
\begin{tabular*}{\columnwidth}{@{\extracolsep{\fill}}lr@{}}
\toprule
Parameter & Range \\
\midrule
$i$ (deg) & $[20, 37]$ \\
$K$ (km\,s$^{-1}$) & $[69, 80]$ \\
$\mstar/\msun$ & $[11, 68]$ \\
Filling factor & $[0.79, 0.9998]$ \\
$e\cos\omega$ & $[-0.04, 0.04]$ \\
$e\sin\omega$ & $[-0.045, 0.032]$ \\
Rotation ratio & $[0.55, 1.65]$ \\
$T_{\rm eff}$ (kK) & $[27.5, 36]$ \\
\midrule
$UBV$ shift (cycles) & $[-0.028, 0.028]$ \\
$\lambda_0$ (deg) & $[175, 235]$ \\
$\Delta P$ (md) & $[-2, 2]$ \\
$\Omega$ (deg) & $[-90, 270]$ \\
$\varpi$ (mas) & $[0.20, 0.85]$ \\
$E(B-V)$ (mag) & $[0.65, 1.5]$ \\
$R_V$ & $[2.3, 5.5]$ \\
$s_{\rm XP}$ (log flux) & $[0, 1]$ \\
Wind at $20\,\mu{\rm m}$ (Jy) & $[0, 0.15]$ \\
Wind index & $[0.1, 1.1]$ \\
\bottomrule
\end{tabular*}
\tablefoot{The rotation ratio is relative to the pseudosynchronous rate. The black hole mean longitude $\lambda_0$ refers to BMJD~57936.375 (TCB). We measure $\Delta P$ relative to 5.599829~d in millidays. The angle $\omega$ is the donor's argument of periastron.}
\end{table}

Besides Table~\ref{tab:priors}, we require $e<0.045$ and apply Gaussian priors of $29\,000\pm1000$~K on $T_{\rm eff}$ and $3.20\pm0.10$ on $\log g$ (cgs) from \citet{Ram25}, using the PoWR inner-boundary values as approximate constraints on the corresponding ELC parameters.

We marginalise over $\Omega$ on a $1^\circ$ grid and reconstruct its posterior at $0.25^\circ$ steps from the MCMC draws. Each ensemble runs 56 walkers for 5000 steps \citep{emcee}, discarding the first 1500 and thinning by four (two ensembles for TLUSTY fits with both astrometric series, one otherwise). Without disc light, effective sample sizes for $\mbh$ are $\sim4100$ (G23, 45 fluxes) and $\sim3100$ (F99).

\subsection{Atmosphere grids and extinction laws}\label{app:atlas}
For LTE ATLAS9 \citep{CK03} we adopt $\log g=3.5$, using the temperature dependence at $\log g=4.0$ above $31\,000$~K (the $\log g=3.5$ grid limit); the grids thus differ in both gravity treatment and LTE assumptions. Across 37 fluxes, F99 lowers $\mbh$ relative to G23 by $3.24\,\msun$ for TLUSTY and $4.26\,\msun$ for ATLAS9 (Table~\ref{tab:atmos}); extending G23 to 45 fluxes raises the respective medians by $0.04$ and $0.02\,\msun$.

\begin{table}[!ht]
\caption{Black hole masses in $\msun$ for fits without disc light.}\label{tab:atmos}
\centering\small
\begin{tabular*}{\columnwidth}{@{\extracolsep{\fill}}lccc@{}}
\toprule
Atmosphere & G23 (45) & G23 (37) & F99 (37)\\
\midrule
TLUSTY & $19.50^{+1.01}_{-1.03}$ & $19.46^{+1.06}_{-1.07}$ & $16.22^{+1.08}_{-1.09}$ \\
ATLAS9 & $20.54^{+0.93}_{-0.97}$ & $20.51^{+0.92}_{-0.99}$ & $16.25^{+1.01}_{-1.03}$ \\
\bottomrule
\end{tabular*}
\tablefoot{Differences use unrounded medians. Parentheses give flux counts.}
\end{table}

\subsection{Disc light and the photocentre}\label{app:disc}
Without \gaia\ astrometry, the median $d_V$ in Sect.~\ref{sec:ext} implies $\sim27\%$ absorption-line dilution \citep[cf.][]{CN09}. Adding the scans reduces the difference in median $\mbh$ between the zero-disc and free-disc G23 fits from $8.5$ to $1.4\,\msun$. Fixing the disc fraction at 2\% gives $\mbh=18.7\pm1.0\,\msun$ and $\Omega=90.3^{+9.4}_{-9.3}$\,deg, whereas setting $d_V=0$ narrows the mass interval by 37\% relative to the free-disc fit. With $d_V$ free across the 37 fluxes through $K_{\rm s}$, switching from G23 to F99 still lowers the median $\mbh$ from $17.91$ to $15.08\,\msun$ ($2.83\,\msun$).

%% file: references.bib
@article{Arenou26,
  author={Arenou, F. and Panuzzo, P. and Leclerc, N. and others},
  title={{Gaia DR4}: Astrometric binary processing},
  year={2026}, journal={\href{https://arxiv.org/abs/2612.04623}{arXiv:2612.04623}}}

@article{CK03,
  author={Castelli, F. and Kurucz, R. L.},
  title={New grids of {ATLAS9} model atmospheres},
  journal={\href{https://arxiv.org/abs/astro-ph/0405087}{IAU Symp.}}, volume={210}, pages={A20}, year={2003},
  eprint={astro-ph/0405087}}

@article{F99,
  author={Fitzpatrick, E. L.},
  title={Correcting for the effects of interstellar extinction},
  journal={\href{https://doi.org/10.1086/316293}{PASP}}, year={1999}, volume={111}, pages={63}, doi={10.1086/316293}}

@article{emcee,
  author={Foreman-Mackey, D. and Hogg, D. W. and Lang, D. and Goodman, J.},
  title={{emcee}: The {MCMC} Hammer},
  journal={\href{https://doi.org/10.1086/670067}{PASP}}, year={2013}, volume={125}, pages={306}, doi={10.1086/670067}}

@article{Gaia16,
  author={{Gaia Collaboration} and Prusti, T. and de Bruijne, J. H. J. and others},
  title={The {Gaia} mission}, year={2016}, journal={\href{https://doi.org/10.1051/0004-6361/201629272}{A\&A}},
  volume={595}, pages={A1}, doi={10.1051/0004-6361/201629272}}

@article{DR4,
  author={{Gaia Collaboration} and Brown, A. G. A. and Vallenari, A. and others},
  title={{Gaia} Data Release 4. Content and properties},
  year={2026}, journal={\href{https://arxiv.org/abs/2612.06191}{arXiv:2612.06191}}}

@article{Mazeh26,
  author={{Gaia Collaboration} and Mazeh, T. and Panuzzo, P. and others},
  title={{Gaia} Data Release 4: Dormant black holes discovered in binaries},
  year={2026}, journal={\href{https://arxiv.org/abs/2612.04279}{arXiv:2612.04279}}}

@article{Gies03,
  author={Gies, D. R. and Bolton, C. T. and Thomson, J. R. and others},
  year={2003}, journal={\href{https://ui.adsabs.harvard.edu/abs/2003ApJ...583..424G/abstract}{ApJ}}, volume={583}, pages={424}}

@article{Gies08,
  author={Gies, D. R. and Bolton, C. T. and Blake, R. M. and others},
  year={2008}, journal={\href{https://doi.org/10.1086/586690}{ApJ}}, volume={678}, pages={1237}, doi={10.1086/586690}}

@article{G23,
  author={Gordon, K. D. and Clayton, G. C. and Decleir, M. and others},
  title={One relation for all wavelengths: The far-ultraviolet to mid-infrared {Milky Way} spectroscopic {R(V)}-dependent dust extinction relationship},
  year={2023}, journal={\href{https://doi.org/10.3847/1538-4357/accb59}{ApJ}}, volume={950}, pages={86}, doi={10.3847/1538-4357/accb59}}

@article{Kravtsov25,
  author={Kravtsov, V. and Bocharova, A. and Veledina, A. and others},
  title={Variability of {X}-ray polarization of {Cyg X-1}},
  journal={\href{https://doi.org/10.1051/0004-6361/202555411}{A\&A}}, year={2025}, volume={701}, pages={A115}, doi={10.1051/0004-6361/202555411}}

@article{MJ21,
  author={Miller-Jones, J. C. A. and Bahramian, A. and Orosz, J. A. and others},
  title={{Cygnus X-1} contains a 21-solar mass black hole---Implications for massive star winds},
  journal={\href{https://doi.org/10.1126/science.abb3363}{Science}}, year={2021}, volume={371}, pages={1046}, doi={10.1126/science.abb3363}}

@article{ELC,
  author={Orosz, J. A. and Hauschildt, P. H.},
  title={The use of the {NextGen} model atmospheres for cool giants in a light curve synthesis code},
  journal={\href{https://ui.adsabs.harvard.edu/abs/2000A\&A...364..265O/abstract}{A\&A}}, year={2000}, volume={364}, pages={265}}

@article{Orosz11,
  author={Orosz, J. A. and McClintock, J. E. and Aufdenberg, J. P. and others},
  title={The mass of the black hole in {Cygnus X-1}},
  year={2011}, journal={\href{https://doi.org/10.1088/0004-637X/742/2/84}{ApJ}}, volume={742}, pages={84}, doi={10.1088/0004-637X/742/2/84}}

@article{Prabu26,
  author={Prabu, S. and Miller-Jones, J. C. A. and Bahramian, A. and others},
  title={A jet bent by a stellar wind in the black hole {X}-ray binary {Cygnus X-1}},
  year={2026}, journal={\href{https://doi.org/10.1038/s41550-026-02828-3}{Nat. Astron.}}, volume={10}, pages={1039},
  doi={10.1038/s41550-026-02828-3}, eprint={2512.09645}}

@article{Rahoui11,
  author={Rahoui, F. and Lee, J. C. and Heinz, S. and others},
  year={2011}, journal={\href{https://doi.org/10.1088/0004-637X/736/1/63}{ApJ}}, volume={736}, pages={63}, doi={10.1088/0004-637X/736/1/63}}

@article{Ram25,
  author={Ramachandran, V. and Sander, A. A. C. and Oskinova, L. M. and others},
  year={2025}, journal={\href{https://doi.org/10.1051/0004-6361/202554184}{A\&A}}, volume={698}, pages={A37}, doi={10.1051/0004-6361/202554184}}

@article{Raskin11,
  author={Raskin, G. and Van Winckel, H. and Hensberge, H. and others},
  year={2011}, journal={\href{https://ui.adsabs.harvard.edu/abs/2011A\&A...526A..69R/abstract}{A\&A}}, volume={526}, pages={A69}}

@article{Reid11,
  author={Reid, M. J. and McClintock, J. E. and Narayan, R. and Gou, L. and Remillard, R. A. and Orosz, J. A.},
  title={The trigonometric parallax of {Cygnus X-1}},
  year={2011}, journal={\href{https://doi.org/10.1088/0004-637X/742/2/83}{ApJ}}, volume={742}, pages={83}, doi={10.1088/0004-637X/742/2/83}}

@article{MONOS,
  author={Trigueros P{\'a}ez, E. and Barb{\'a}, R. H. and Negueruela, I. and others},
  year={2021}, journal={\href{https://ui.adsabs.harvard.edu/abs/2021A\&A...655A...4T/abstract}{A\&A}}, volume={655}, pages={A4}}

@article{Hermes,
  author={Van Winckel, H. and Prins, S. and Raskin, G. and others},
  year={2026}, journal={\href{https://arxiv.org/abs/2609.22029}{A\&A}}, volume={715}, pages={A245}, eprint={2609.22029}}

@article{Z23,
  author={Zdziarski, A. A. and Veledina, A. and Szanecki, M. and others},
  title={Evidence for a black hole spin--orbit misalignment in the {X}-ray binary {Cyg X-1}},
  year={2023}, journal={\href{https://doi.org/10.3847/2041-8213/ace2c9}{ApJ}}, volume={951}, pages={L45}, doi={10.3847/2041-8213/ace2c9}}

@article{B99,
  author={Brocksopp, C. and Tarasov, A. E. and Lyuty, V. M. and Roche, P.},
  title={An improved orbital ephemeris for {Cygnus X-1}},
  year={1999}, journal={\href{https://ui.adsabs.harvard.edu/abs/1999A\&A...343..861B/abstract}{A\&A}}, volume={343}, pages={861}}

@article{Opt23,author={Kravtsov, V. and Veledina, A. and Berdyugin, A. V. and others},
title={Peering into the tilted heart of {Cyg X-1} with high-precision optical polarimetry},
year={2023},journal={\href{https://doi.org/10.1051/0004-6361/202346932}{A\&A}},volume={678},pages={A58},doi={10.1051/0004-6361/202346932}}

@article{Jet01,author={Stirling, A. M. and Spencer, R. E. and de la Force, C. J. and others},
title={A relativistic jet from {Cygnus X-1} in the low/hard X-ray state},
journal={\href{https://doi.org/10.1046/j.1365-8711.2001.04821.x}{MNRAS}},year={2001},volume={327},pages={1273},doi={10.1046/j.1365-8711.2001.04821.x}}

@article{SZ07,author={Szostek, A. and Zdziarski, A. A.},year={2007},journal={\href{https://doi.org/10.1111/j.1365-2966.2006.11346.x}{MNRAS}},volume={375},pages={793},doi={10.1111/j.1365-2966.2006.11346.x}}

@article{IX22,author={Krawczynski, H. and Muleri, F. and Dov{\v c}iak, M. and others},
title={Polarized x-rays constrain the disk-jet geometry in the black hole x-ray binary {Cygnus X-1}},year={2022},journal={\href{https://doi.org/10.1126/science.add5399}{Science}},volume={378},pages={650},doi={10.1126/science.add5399}}

@article{W75,author={Wright, A. E. and Barlow, M. J.},title={The radio and infrared spectrum of early-type stars undergoing mass loss},year={1975},journal={\href{https://doi.org/10.1093/mnras/170.1.41}{MNRAS}},volume={170},pages={41},doi={10.1093/mnras/170.1.41}}

@article{SS73,author={Shakura, N. I. and Sunyaev, R. A.},title={Black holes in binary systems. Observational appearance},year={1973},journal={\href{https://ui.adsabs.harvard.edu/abs/1973A\&A....24..337S/abstract}{A\&A}},volume={24},pages={337}}

@article{MASS,author={Skrutskie, M. F. and Cutri, R. M. and Stiening, R. and others},title={The Two Micron All Sky Survey ({2MASS})},year={2006},journal={\href{https://doi.org/10.1086/498708}{AJ}},volume={131},pages={1163},doi={10.1086/498708}}

@article{Cohen03,author={Cohen, M. and Wheaton, W. A. and Megeath, S. T.},year={2003},journal={\href{https://doi.org/10.1086/376474}{AJ}},volume={126},pages={1090},doi={10.1086/376474}}

@article{WISE,author={Wright, E. L. and Eisenhardt, P. R. M. and Mainzer, A. K. and others},year={2010},journal={\href{https://doi.org/10.1088/0004-6256/140/6/1868}{AJ}},volume={140},pages={1868},doi={10.1088/0004-6256/140/6/1868}}

@article{IRS,author={Houck, J. R. and Roellig, T. L. and van Cleve, J. and others},year={2004},journal={\href{https://ui.adsabs.harvard.edu/abs/2004ApJS..154...18H/abstract}{ApJS}},volume={154},pages={18}}

@article{Webster72,author={Webster, B. L. and Murdin, P.},year={1972},journal={\href{https://doi.org/10.1038/235037a0}{Nature}},volume={235},pages={37},doi={10.1038/235037a0},title={{Cygnus X-1}---a spectroscopic binary with a heavy companion?}}

@article{Bolton72,author={Bolton, C. T.},year={1972},journal={\href{https://doi.org/10.1038/235271b0}{Nature}},volume={235},pages={271},doi={10.1038/235271b0},title={Identification of {Cygnus X-1} with {HDE 226868}}}

@article{Gies86,author={Gies, D. R. and Bolton, C. T.},year={1986},journal={\href{https://doi.org/10.1086/164172}{ApJ}},volume={304},pages={389},doi={10.1086/164172}}

@article{Sowers98,author={Sowers, J. W. and Gies, D. R. and Bagnuolo, Jr., W. G. and others},year={1998},journal={\href{https://ui.adsabs.harvard.edu/abs/1998ApJ...506..424S/abstract}{ApJ}},volume={506},pages={424},title={Tomographic analysis of {H}$\alpha$ profiles in {HDE 226868/Cygnus X-1}}}

@article{Tar03,author={Tarasov, A. E. and Brocksopp, C. and Lyuty, V. M.},year={2003},journal={\href{https://ui.adsabs.harvard.edu/abs/2003A\&A...402..237T/abstract}{A\&A}},volume={402},pages={237}}

@article{CN09,author={Caballero-Nieves, S. M. and Gies, D. R. and Bolton, C. T. and others},year={2009},journal={\href{https://doi.org/10.1088/0004-637X/701/2/1895}{ApJ}},volume={701},pages={1895},doi={10.1088/0004-637X/701/2/1895},title={The ultraviolet spectrum and physical properties of the mass donor star in {HD 226868 = Cygnus X-1}}}

@article{Lucy05,author={Lucy, L. B.},year={2005},journal={\href{https://ui.adsabs.harvard.edu/abs/2005A\&A...439..663L/abstract}{A\&A}},volume={439},pages={663},title={Spectroscopic binaries with elliptical orbits}}

@article{FIES,author={Telting, J. H. and Avila, G. and Buchhave, L. and others},year={2014},journal={\href{https://doi.org/10.1002/asna.201312007}{Astron. Nachr.}},volume={335},pages={41},doi={10.1002/asna.201312007},title={{FIES}: The high-resolution fiber-fed echelle spectrograph at the {Nordic Optical Telescope}}}

@article{Holl23,author={Holl, B. and Fabricius, C. and Portell, J. and others},year={2023},journal={\href{https://doi.org/10.1051/0004-6361/202245353}{A\&A}},volume={674},pages={A25},doi={10.1051/0004-6361/202245353},title={{Gaia} Data Release 3. {Gaia} scan-angle-dependent signals and spurious periods}}

@article{B02,author={Brocksopp, C. and Fender, R. P. and Pooley, G. G.},year={2002},journal={\href{https://ui.adsabs.harvard.edu/abs/2002MNRAS.336..699B/abstract}{MNRAS}},volume={336},pages={699},title={The orbital modulation in the radio emission of {Cygnus X-1}}}

@article{St24,author={Steiner, J. F. and Nathan, E. and Hu, K. and others},year={2024},journal={\href{https://doi.org/10.3847/2041-8213/ad58e4}{ApJ}},volume={969},pages={L30},doi={10.3847/2041-8213/ad58e4}}

@article{RVS26,author={Blomme, R. and Fr{\'e}mat, Y. and Marchal, O. and others},title={{Gaia Data Release 4}: Epoch Radial Velocity Spectrometer spectra and radial velocities},year={2026},journal={\href{https://arxiv.org/abs/2612.04042}{arXiv:2612.04042}}}

@article{Hubeny25,
  author={Hubeny, I. and Bohlin, R. and Gordon, K. and Fitzpatrick, E.},
  title={New Libraries of Nonlocal Thermodynamic Equilibrium Model Spectra for O and Early-B Stars},
  journal={\href{https://doi.org/10.3847/1538-3881/adb1bf}{AJ}},year={2025},volume={169},pages={178},doi={10.3847/1538-3881/adb1bf}}

@article{BEAST,
  author={Gordon, K. D. and Fouesneau, M. and Arab, H. and others},
  title={The BEAST: Bayesian Extinction and Stellar Tool},
  journal={\href{https://doi.org/10.3847/0004-637X/826/2/104}{ApJ}},year={2016},volume={826},pages={104},doi={10.3847/0004-637X/826/2/104}}

@article{Li26,
  author={Li, Y. and Shen, X. and Lin, Z. and others},
  title={Geometric Determination of Both Component Masses and Orbital Elements in {PSR B1259-63/LS 2883}},
  year={2026}, journal={\href{https://arxiv.org/abs/2612.15999}{arXiv:2612.15999}}}

@article{Moldon26,
  author={Mold{\'o}n, J. and Rib{\'o}, M. and Miller-Jones, J. C. A. and Deller, A. T. and Ramos, P.},
  title={Weighing a young pulsar and its Be companion with {Gaia DR4}, {VLBI}, and pulsar timing},
  year={2026}, journal={\href{https://arxiv.org/abs/2612.24397}{arXiv:2612.24397}}}

@article{Rao20,
  author = {Rao, A. and Gandhi, P. and Knigge, C. and Paice, J. A. and Leigh, N. W. C. and Boubert, D.},
  title = {Kinematic study of the association Cyg OB3 with Gaia DR2},
  journal = {\href{https://academic.oup.com/mnras/article/495/1/1491/5829864}{MNRAS}},
  year = {2020},
  volume = {495},
  pages = {1491}
}
